\documentclass[11pt]{article}

\usepackage{cite}
\usepackage{color}
\usepackage{amsfonts}
\usepackage{amsmath}
\usepackage{latexsym}
\usepackage{graphicx}
\usepackage{amssymb}
\usepackage{bm}

\numberwithin{equation}{section}
\allowdisplaybreaks

\newcommand{\rf}[1]{(\ref{#1})}
\newcommand{\beq}{\begin{equation}}

\newcommand{\eeq}{\end{equation}}
\newcommand{\bea}{\begin{eqnarray}}
\newcommand{\eea}{\end{eqnarray}}

\newcommand{\e}{\mbox{e}}
\renewcommand{\d}{\mbox{d}}

\newcommand{\lam}{\lambda}
\newcommand{\del}{\delta}
\newcommand{\al}{\alpha}
\newcommand{\eps}{\epsilon}
\newcommand{\la}{\langle}
\newcommand{\lan}{\left\la}
\newcommand{\ra}{\rangle}
\newcommand{\ran}{\right\ra}
\newcommand{\Tr}{{\rm tr}\,}
\newcommand{\tf}{\tilde{f}}
\newcommand{\tw}{\tilde{w}}
\newcommand{\sql}{\sqrt{\lambda}}

\newcommand{\dg}{\dagger}
\newcommand{\prt}{\partial}
\newcommand{\CH}{{\cal{H}}}
\newcommand{\tPhi}{{\tilde{\Phi}}}
\newcommand{\tPi}{{\tilde{\Pi}}}

\newcommand{\hH}{{\hat{\CH}}}

\newcommand{\hPsi}{{\hat{\Psi}}}

\newcommand{\hf}{{\hat{f}}}

\def\[#1\]{\begin{align}#1\end{align}}
\begin{document}

\hfuzz=100pt

\begin{center}
\vspace{24pt}
{ \large \bf CDT String Field Theory as a Fokker Planck-Hamiltonian}

\vspace{30pt}

{\sl Jan Ambj\o rn}$\,^{a,b}$,  {\sl Yuki Sato}$\,^{c,d}$ and {\sl Yoshiyuki Watabiki}$\,^{e}$

\vspace{24pt}
{\footnotesize

$^a$~The Niels Bohr Institute, Copenhagen University\\
Blegdamsvej 17, DK-2100 Copenhagen \O , Denmark.\\
{ email: ambjorn@nbi.dk}\\

\vspace{10pt}

$^b$~Institute for Mathematics, Astrophysics and Particle Physics
(IMAPP),\\ Radboud University Nijmegen, Heyendaalseweg 135, 6525 AJ, \\
Nijmegen, The Netherlands

\vspace{10pt}

$^c$Department of Mechanical and System Engineering, University of Fukui\\
3-9-1 Bunkyo, Fukui-shi, Fukui 910-8507, Japan\\
email: yukisato@u-fukui.ac.jp

\vspace{10pt}
$^d$Department of Physics, Nagoya University Chikusaku, Nagoya 464-8602, Japan

\vspace{10pt}

$^e$~Department of Physics, Institute of Science Tokyo,\\ 
 Oh-okayama 2-12-1, Meguro-ku, Tokyo 152-8551, Japan\\
email: yoshiyuki.watabiki@gmail.com

}

\end{center}
\vspace{30pt}

\begin{center}
{\bf Abstract}
\end{center}

\noindent
Associated with Generalized Causal Dynamical Triangulations (GCDT) is 
 a string field theory that describes the propagation of 
  one-dimensional spatial universes in proper time. Certain GCDT amplitudes where 
  the proper time goes to infinity are reproduced by a matrix model.
We show that the Fokker-Planck Hamiltonian  related to the matrix model 
is identical to the GCDT string field theory Hamiltonian. This implies that the stochastic time 
associated with the matrix model Fokker-Planck Hamiltonian  
can be identified with the proper time used in the 
GCDT theory. All results, including the matrix model results, refer directly to continuum 
physics. No scaling limits are needed.

\vspace{12pt}
\noindent

%\vfill

\newpage

\section{Introduction}
\label{introduction}

Non-critical string field theory has provided us with useful insight into the subtleties of 
``real'' string field theory, in particular when it comes to the question of the Hamiltonian 
representing the  string field theory \cite{kawai1,kawai2,kawai3,watabiki}. Later  the so-called
two-dimensional Causal Dynamical Triangulations (CDT) theory of gravity was introduced\cite{al1}. 
It can be viewed as a version \cite{agsw} of two-dimensional Ho\v{r}ava--Lifshitz gravity \cite{horava}, and its generalization, that allowed for topology changing processes, was denoted  
Generalized CDT (GCDT) \cite{al2}. It can also be formulated as a string field theory \cite{alwwz},
which  in some sense is  much simpler than the non-critical string field theory. 
Firstly, it can be formulated directly in the continuum, without 
any reference to a non-trivial scaling limit where ``non-universal'' terms have to be discarded and 
the actual scaling does not have an intuitive interpretation.  Secondly, it contains a simple 
kinetic term, describing the ``free'' propagation of a string (i.e.\ space) that can 
not split in two or merge 
with another string. Thirdly, the Hilbert space associated with the Hamiltonian of this 
non-interacting CDT string serves as the natural building block for the Fock-space of 
the interacting GCDT string field theory, in the same way as the Hilbert space  of a
one-particle Hamiltonian serves as the building block for the Fock-space of  many-body 
Hamiltonians in solid state physics.

It was realized in \cite{kawai4}  that the non-critical string field theory could be described from the 
point of view of stochastic quantization where the stochastic time is related to 
the proper time used in the string field theory. At the same time it was shown that the 
Hamiltonian in the non-critical string field theory could be obtained from matrix models 
describing the non-critical string theories as the Fokker-Planck Hamiltonian associated to 
the matrix model action \cite{jevicki,sy}. 
However, one has to take the  double scaling limit of the matrix models
to identify the non-critical string theory Hamiltonian, and  this Hamiltonian 
does not have a simple kinetic term.

In the context of GCDT it is also possible to view the string field theory as originating 
from a process of stochastic quantization, where the stochastic time is identified 
with the proper time of GCDT \cite{stochastic1}. However, as mentioned above, 
this identification takes place 
directly in the continuum and there is no need to take a double scaling limit.

A certain class of observables in GCDT (the so-called loop correlators) can be calculated
from a matrix model \cite{cdt-matrix}, and again, this matrix model then describes directly continuum 
physics. It is thus of interest to investigate if stochastic quantization related to this 
matrix integral will lead to the GCDT string field theory Hamiltonian and thus a much 
larger class of observables than the loop correlators, {which are the observables related 
to 2d gravity that are readily calculated using matrix models}.

\section{The CDT matrix integral}\label{cdt-integral}

The GCDT matrix integral is 
\[
Z(\lam,g) = \int D\psi\ e^{- \frac{N}{g}  S }\ , \quad S =  
\text{tr} \left( \lam \psi - \frac{1}{3}\psi^3 \right)\ , 
\label{j0}
\]
where $\psi$ is an $N\times N$ Hermitian matrix, and $D \psi$ the flat measure on the space of Hermitian matrices. The CDT string field interpretation is that $\lam$ is the cosmological constant while 
$g$ is the string coupling constant, as we will discuss below.

$Z(\lam,g)$ and observables related to $Z(\lam,g)$ have a large $N$ expansion. As an example
consider the so-called disk amplitude 
\beq\label{j1}
\tw(z) =  \lan\frac{1}{N} \Tr \frac{1}{ z - \psi} \ran = 
\frac{1}{Z(\lam,g)} \int D\psi\ e^{- N  S } \frac{1}{N} \Tr \frac{1}{ z - \psi},
\eeq
which has an expansion 
\beq\label{j2}
 \tw(z) = \tw_0(z) + \frac{1}{N^2} \,\tw_1(z)+ 
 \frac{1}{N^4}\, \tw_2(z)  + \cdots.
 \eeq
To leading order in $1/N^2$ one has \cite{cdt-matrix}
\beq\label{j3}
\tw_0(z) =  \frac{\lam -z^2 + (z-\al)\sqrt{(z+\al)^2 - \frac{2g}{\al}}}{2g},
\qquad \al^3 - \lam \al +g=0,
\eeq
where $\al$ is chosen as the largest solution, i.e.\ $\al \to \sqrt{\lam}$ for $g \to 0$.
When $z$ is positive and real it can be viewed as a boundary cosmological constant for the
quantum gravity theory related to the matrix integral. $w_0(z)$ is a holomorphic function 
of $z$ except for a cut 
\beq\label{j3a}
{\rm cut} = \Big[-\alpha_+,  -\alpha_- \Big],
\quad \alpha_{\pm}= \alpha \pm \sqrt{\frac{2g}{\al}},
 \qquad \frac{g}{\lam^{3/2}} < \frac{2}{3 \sqrt{3}} . 
\eeq
When $g$ (which is assumed to be positive) 
satisfies the inequality in eq.\ \rf{j3a} the cut is located on the negative 
real axis. We will assume this in the following. In the context of the large $N$ expansion
the eigenvalues of $\psi$ will be located on this cut. This is also the case 
when one calculates $\tw(z)$
to any finite order in the $1/N$ expansion and $\tw(z)$ calculated this way will also be a 
holomorphic function except on the cut \rf{j3a}. One has 
\beq\label{j4}
w(\ell) = \lan \frac{1}{N} \Tr \e^{\ell \psi} \ran, \qquad \tw(z) = \int_0^\infty d\ell \; \e^{-\ell z} \tw(\ell),
\eeq
i.e.\ $\tw(z)$ is the Laplace transform of $w(\ell)$. In the matrix model interpretation 
$w(\ell)$ represents the so-called disk amplitude: the summation over all 2d manifolds
with one boundary  of length $\ell$ and where one point on the boundary is marked 
(distinguished as a special point). For completeness let us note that 
\beq\label{j4a}
w_0(\ell) = \frac{ k}{2g} \,\frac{\e^{-\al \ell}}{\ell^2} \Big( 2(\al \ell +1) I_1(k \ell)-k \ell \, I_0(k \ell)\Big),
\quad k = \sqrt{\frac{2g}{\al}}.
\eeq
$w_0(\ell=0) =1$ and $w_0(\ell)$ falls off like $\e^{-\al_- \ell}/\ell^{3/2}$ for $\ell \to \infty$
provided $g> 0$. For $g=0$ one has $\al_-= \sqrt{\lam}$ and 
the fall off is purely exponential, $\e^{ -\sqrt{\lam} \ell}$.

Since $\tw(z)$ is holomorphic at $z=\infty$ it has a power expansion in $1/z$, which can be 
obtained directly from \rf{j1} or from \rf{j4} by expansing $w(\ell)$ in powers of $\ell$. Similarly,
$\tw(z)$ is holomorphic around 0 and the power expansion in $z$ is obtained by expanding 
the integrand in \rf{j4} in powers of $z$. Thus
\beq\label{j5}
\tw(z) = \frac{1}{N} \sum_{n=0}^\infty  \frac{ \lan\Tr \psi^n\ran}{z^{n+1}} , \qquad 
\tw(z) =  -\frac{1}{N} \sum_{n=0}^\infty \lan \Tr  \psi^{-(n+1)}\ran (-z)^n.
\eeq
The regions of convergence of the two expansions will not overlap, but $\tw(z)$ will be 
holomorphic in a region that includes both, and in addition it is 
square integrable along vertical paths in the complex plane lying to the right of the cut.
$\tw(z)$ thus belongs to the so-called Hardy functions $H^2(D)$, the holomorphic functions $f(z)$
on the half plane $D = \{ z= x+iy\, | \, x > 0\}$ that are square integrable along vertical paths in $D$
and along the imaginary axis (where $x=0$). A Paley-Wiener theorem states
that $H^2$ is a Hilbert space that is unitarily mapped to the Hilbert space of square
integrable functions $f (\ell)$  on the positive real axis by the Laplace transformation
(see \cite{hardy} for a pedagogical review):
\beq\label{j6}
\tf(z) = \int_0^\infty d\ell \, \e^{-z \ell} f(\ell), \qquad f(\ell) = 
\int_{c-i \infty}^{c+i\infty}  \frac{dz}{2\pi i}\;\e^{z \ell} \tf(z)
\eeq
where $c \geq 0$ and\footnote{The standard sesquilinear form of the scalar products would be 
\beq\label{j8}
\la f_1 | f_2\ra = \int_0^\infty d\ell f^*_1(\ell) f_2(\ell) = 
\int_{-i\infty}^{i\infty}  \frac{dz}{2\pi i}  \tf_1^*(z) \tf_2(-z^*) =  
\int_{-\infty}^{\infty}  \frac{dy}{2\pi }  \tf_1^*(iy) \tf_2(iy).
\eeq
However, the real form \rf{j7} is more convenient for us.} 
\beq\label{j7}
\int_{-i\infty}^{i \infty} \frac{dz}{2\pi i} \; \tf_1(z) \tf_2(-z) = \int_0^\infty d\ell \; f_1(\ell) f_2(\ell).
\eeq 
The set of functions we consider, like $\tw(z)$, are, as mentioned, not only square integrable
at the imaginary axis, but also holomorphic there, and one can choose any $c$ to the right 
of the cut in formula \rf{j6} for the inverse Laplace transform.

\section{The Fokker-Planck Hamiltonian}\label{fokker-planck}

For the action $S[\psi]$ and the partition function  \rf{j0}
one has a Fokker-Planck Hamiltonian  
\beq\label{a1}
H_{\text{fp}} = -\sum_{i,j=1}^N\frac{\prt}{\prt \psi_{ij}} \left[\frac{g}{N}\frac{\prt}{\prt \psi_{ji}}  + \frac{\prt S}{\prt \psi_{ji}} \right]
\eeq
that determines the time evolution of a `probability' distribution $P(\psi,t)$
\beq\label{a2}
\frac{\prt P(\psi,t)}{\prt t} = -H_{\rm fp} \; P(\psi,t)
\eeq
where the so-called stochastic time $t$ refers to the fact that 
$P(\psi,t)$ can be viewed as arising from a stochastic differential equation, the Langevin
equation,  for $\psi(t)$:
\beq\label{a3}
\frac{d  \psi_{ij}}{d t}= - \frac{\prt S}{\prt \psi_{ji}} + \sqrt{2 g} \, \nu_{ij}(t),
\quad \la \nu_{ij}(t) \nu_{kl}(t')\ra =  \frac{1}{N}\, \delta_{ik}\delta_{jl} \delta(t-t') 
\eeq
where $\nu_{ij}(t)$ is a matrix-valued Gaussian noise term. Given any initial value $\psi_0$
(or initial distribution $P_0(\psi)$) at $t_0$, the $\psi_0$ will evolve in time according to \rf{a3}, and 
by taking the functional average over noise,  a time dependent probability distribution $P(\psi,t)$
will be generated that satisfies the Fokker-Planck equation \rf{a2} and where 
\beq\label{a4}
P(\psi,t_0) = \delta(\psi -\psi_0), \quad {\rm implies} \quad
P(\psi,t) = 
 \la \psi | \, \e^{-(t-t_0) H_{\rm fp}} |\psi_0\ra.
\eeq
For completeness we present a derivation of this result in Appendix 1, {since we will later 
discuss a modified Fokker-Planck  Hamiltonian that appears as a by-product of the derivation 
(defined in eq.\ \rf{d10} in the Appendix)}.
For any ``observable'' $\cal{O}(\psi)$ this leads to a time-dependent observable
 $\la{\cal{O}}(\psi(t))\ra_\nu$,
which can be viewed as following $\psi$ from its initial value $\psi_0$ at $t_0$ to $t$ for 
each noise term $\nu(t)$ and then averaging over the Gaussian distribution of the noise. One
can  show that 
\beq\label{a5}
\la{\cal{O}}(\psi(t))\ra_\nu = \int D \psi \; P(\psi,t) \;{ \cal{O}}(\psi).
\eeq
Using \rf{a2}   $\la{\cal{O}}(\psi(t))\ra_\nu$ satisfies the following equation
\beq\label{a6}
\frac{\prt}{\prt t}  \la{\cal{O}}(\psi(t))\ra_\nu = 
 \int D \psi \; { \cal{O}}(\psi)\, \frac{\prt}{\prt t}  P(\psi,t) =
- \int D \psi \;  { \cal{O}}(\psi) \; H_{\rm fp} (\psi)  P(\psi,t). 
\eeq
By a partial integration we then obtain
\beq\label{a7}
\frac{\prt}{\prt t}  \la{\cal{O}}(\psi(t))\ra_\nu =
- \int D \psi \;  P(\psi,t)   H^\dg_{\rm fp} (\psi) { \cal{O}}(\psi)=
 -\la H^\dg_{\rm fp} (\psi) { \cal{O}}(\psi) \ra_\nu, 
 \eeq
 where
 \beq\label{a8}
 H^\dg_{\text{fp}} = -\sum_{i,j=1}^N\left[\frac{g}{N}\frac{\prt}{\prt \psi_{ij}}  - \frac{\prt S}{\prt \psi_{ij}} \right]\frac{\prt}{\prt \psi_{ji}} .
\eeq
In this way we can say that $ H^\dg_{\text{fp}}$ is linked to  the time evolution of 
operators  $\la{\cal{O}}(\psi(t))\ra_\nu$. Usually we are not that interested in this time 
evolution since our interest most often is calculating observables related to the  path integral 
\rf{j0} and these are obtained  from \rf{a5} only in the $t \to \infty$ limit. In this 
limit it is often true that   $P(\psi,t) \to P_{\rm eq}(\psi)$, an ``equilibrium'' distribution, and
 then that $\prt P(\psi,t)/\prt t \to 0$ and consequently $H_{\rm fp} P(\psi,t) \to 0$. 
 An obvious candidate for an ``equilibrium'' solution $P_{\rm eq}(\psi)$ is:
\beq\label{a9}
H_{\rm fp} P_{\rm eq}(\psi) = 0 \quad {\rm for} \quad 
P_{\rm eq}(\psi) = \frac{\e^{-\frac{N}{g} S(\psi)}}{Z(\lam,g)},
\quad Z(\lam,g) = \int D \psi \; \e^{-\frac{N}{g} S},
\eeq
and eq.\ \rf{a5} then reads
\beq\label{a10}
\lim_{t \to\infty} \la{\cal{O}}(\psi(t))\ra_\nu = \frac{1}{Z(\lam,g)} 
\int D\psi \;\e^{-\frac{N}{g} S(\psi)}\, {\cal{O}}(\psi) = 
\la {\cal{O}} \ra
\eeq
i.e.\ the stochastic, time dependent, expectation value of an observable will go to the 
ordinary expectation value of the observable as defined by the matrix model 
path integral. {Strictly speaking this assumes that the probability distribution 
\rf{a9} is well defined, which depends on the action $S(\psi)$ and the range 
of integration. We will assume that at least some formal expansion in the coupling constants 
exists.} In the  $t \to \infty$ limit eq.\ \rf{a7} becomes 
\beq\label{a10a}
0 = \la H^\dg_{\rm fp} (\psi) { \cal{O}}(\psi) \ra,
\eeq
which can be viewed as a Dyson-Swinger equation for the matrix model, as is seen when it is 
explicitly written as 
\beq\label{a10b}
0=\int d\psi \,\e^{-N\,S[\psi]}
 \left[-\frac{g}{N}\frac{\prt}{\prt \psi_{ij}}  +\frac{\prt S}{\prt \psi_{ij}} \right]  \frac{\prt}{\prt \psi_{ji}} 
{ \cal{O}}(\psi)  = \int d\psi \frac{\prt}{\prt \psi_{ij}} 
  \left[-\frac{g}{N}\,\e^{-N\,S[\psi]} \frac{\prt}{\prt \psi_{ji}}{\cal{O}}(\psi) \right].
  \eeq
We will later study  eq.\ \rf{a10a} in the case where ${\cal{O}}(\psi) = \frac{1}{N}\Tr e^{\ell \psi}$.

In the following we will see that $H_{\rm fp}^\dg$ is identical to the string field theory 
Hamiltonian encountered in GCDT and thus determines the time evolution of the strings.   
This implies that  time is not an artificial ``stochastic'' time, but can be identified as 
the proper time entering in GCDT string field theory.

\section{String field theory and the Fokker-Planck Hamiltonian}\label{sft-fp}

$H_{\text{fp}}^\dg$ in eq.\   \rf{a8} is defined in terms of 
the matrix entries $\psi_{ij}$ and $\prt/\prt \psi_{ij}$, but it 
is invariant under $U(N)$ transformations {$ \psi \to U \psi U^\dg$}. {Further, we will 
restrict ourselves to consider only the action of $H_{\text{fp}}^\dg$ on 
the subspace of functions $f(\psi)$ that are likewise 
invariant under unitary conjugation $ \psi \to U \psi U^\dg$. More precisely, expressing
the Hermitian matrices in terms of  diagonal matrices $X$ and unitary matrices $U$,
writing $\psi = U X U^\dg$, leads to 
\beq\label{x1}
\sum_{i,j=1}^N\frac{\prt}{\prt \psi_{ij}} \frac{\prt}{\prt \psi_{ji}} = \sum_{i=1}^N
\frac{1}{\Delta^2(x)}
\frac{\prt }{\prt x_i} \Delta^2(x) \frac{\prt }{\prt x_i} + 
\sum_{1\leq i < j \leq N}\frac{L^2_{ij}}{(x_i - x_j)^2}, \quad \Delta(x) = \!\!\!\!\!\prod_{1 \leq i < j \leq N} 
(x_i-x_j).
\eeq
$\Delta(x)$ is the Vandemonde determinant and the Jacobian, changing coordinates from 
$\psi$ to $X$ and $U$, is proportional to $\Delta^2(x)$. Finally $L_{ij}^2$ is a differential 
operator, dual to $(U^\dg dU)_{ij}^2$ acting entirely on the $U$-variables. Thus, acting on 
functions $f(\psi)$ invariant under unitary conjugate and thus only depending on the 
eigenvalues $x_i$ of $\psi$, we can ignore the angular part of the matrix Laplacian \rf{x1}.
Similarly one has for the first order differential operator 
\beq\label{x2}
\sum_{i,j=1}^N(\psi^n)_{ij} \frac{\prt}{\prt \psi_{ij} }= \sum_{i=1}^N x_i^n \frac{\prt}{\prt x_i},
\eeq
 i.e. such operators are completely independent of the $U$-variables and only act 
 on the eigenvalues of $\psi$. 
 We now express the part of  $H_{\text{fp}}^\dg $ that acts on functions 
 invariant under unitary conjugation in terms of  a suitable set of $U(N)$ invariant operators. }
We will discuss three different set of such operators:
\bea\label{a11}
\Phi(\ell)& =& \frac{1}{N} \Tr \, \e^{\ell \psi}, \qquad \Pi(\ell) = \frac{\prt}{\prt \Phi(\ell)}, \qquad 
 \frac{\prt \Phi(\ell')}{\prt \Phi(\ell)}  = \del(\ell -\ell').
 \\ \label{a12}
 \tPhi(z)& =& \int_0^\infty d\ell\, \e^{-z \ell} \Phi(\ell) = \frac{1}{N} \Tr \, \frac{1}{z- \psi},
 \qquad \tPi(z) =  \frac{\prt}{\prt \tPhi(z)}.
 \\
 \label{a13}
 \Phi_n &=&  \frac{1}{N} \Tr \psi^n, \quad n=0,1,\ldots, \qquad \Pi_n = \frac{\prt }{\prt \Phi_n}.
 \quad n=1,2,\ldots
 \eea

As discussed in Sec.\ \ref{cdt-integral} we will assume we are working in the large $N$ expansion.
Thus we can consider the $\Phi_n$ as independent $U(N)$ invariant operators\footnote{For 
finite $N$ one can express $\Phi_n$, $n > N$ in terms of $\Phi_n$s where $n \leq N$.}.
Both $\Phi(\ell)$ and $\tPhi(z)$ can be considered as generating operators for the $\Phi_n$s:
\beq\label{a14}
\Phi(\ell) = \sum_n \frac{\ell^n}{n!} \Phi_n, 
\quad \Phi_n = \frac{d^n}{d \ell^n} \Phi(\ell) \Big|_{\ell \to 0^+} ,
\qquad \tPhi(z) = \sum_n \frac{ \Phi_n}{z^{n+1}}.
\eeq
Similarly, $\Pi(\ell)$ and $\tPi(z)$ can be expressed in terms of the $\Pi_n$s:
\beq\label{a15}
\frac{\prt}{\prt \Phi(\ell)} = \sum_n \frac{ \prt \Phi_n}{\prt \Phi(\ell)}\;\frac{\prt}{\prt \Phi_n} \quad
{\rm or} \quad 
\Pi(\ell) = \sum_n \frac{d^n}{d\tilde{\ell}^n} \del(\ell-\tilde{\ell}) \Big|_{\tilde{\ell} \to 0^+} \; \Pi_n,
\eeq
\beq\label{a16}
\tPi(z) = \int_0^\infty d\ell \; \e^{-z\ell} \Pi(\ell) =
\sum_n  \frac{d^n}{d\tilde{\ell}^n} \int_0^\infty d\ell \; \e^{-z\ell} \del(\ell-\tilde{\ell}) 
\Big|_{\tilde{\ell} \to 0^+} \; \Pi_n = \sum_n (-z)^n \Pi_n.
\eeq
One can readily check that 
\beq\label{a17}
[ n \Pi_n,\Phi_m ] = n \del_{nm}, \quad [\ell \Pi(\ell),\Phi(\ell')] = \ell \del(\ell-\ell'), \quad
[ -\prt_z \tPi(z), \tPhi(z')] = \frac{1}{(z+z')^2},
\eeq
where $(z+z')^{-2}$ indeed is the Laplace transform of $\ell \del(\ell-\ell')$.
{Note that $\Pi_0$ is not defined by \rf{a13} since $\Phi_0 = 1$. However, a consistent definition
of $\Pi_0$ is to use \rf{a16} to declare that $\Pi_0= \tPi(0)$.}

Since one has 
\beq\label{a18}
\frac{\prt}{\prt \psi_{ji}} = \int_0^\infty d\ell \; \frac{\prt \Phi (\ell)}{\prt \psi_{ji}} \frac{\prt}{\prt \Phi(\ell)}
= \frac{1}{N} \int d\ell \,\ell \Big( \e^{\ell \psi} \Big)_{ij} \Pi (\ell)
\eeq
and 
\beq\label{a18a}
\sum_{i,j=1}^N\frac{\prt}{\prt \psi_{ij}} \Big( \e^{\ell \psi} \Big)_{ij} = \int d\ell' \int d\ell''\, \del(\ell-\ell' - \ell'') \,
\Tr \e^{\ell' \psi}\, \Tr \e^{\ell'' \psi},
\eeq
one can  express $H^\dg_{\text{fp}}$ defined by \rf{a8} in terms of $\Phi(\ell)$  
and $\Pi(\ell)$ :
\beq\label{a19}
\sum_{i,j=1}^N \Big(\lam \del_{ij} - \psi^2_{ji}\Big)\frac{\prt}{\prt \psi_{ji}} 
=  \int_0^\infty d\ell \, \ell \, \Big( \lam \Phi(\ell) - \frac{\prt^2}{\prt \ell^2} \Phi(\ell) \Big) \Pi(\ell) , 
\eeq
\bea\label{a20}
\sum_{i,j=1}^N \frac{1}{N}\frac{ \partial }{\partial \psi_{ji}}\frac{ \partial }{\partial \psi_{ij}}  &=& 
\int_0^\infty\!\!\! \!d\ell' \int_0^\infty\!\!\! \! d\ell'' \Phi(\ell') \Phi(\ell'') (\ell'+\ell'')\Pi(\ell'+\ell") 
\nonumber\\ +
&&
\frac{1}{N^2} \int_0^\infty\!\!\! \! d\ell' \int_0^\infty \!\!\! \!d\ell'' \Phi(\ell'+\ell') \ell'\Pi(\ell') \ell'' \Pi(\ell''),
\eea 
and by a partial integration one obtains 
\beq\label{a20a}
\int_0^\infty d\ell \, \ell \, \Big( \lam \Phi(\ell) - \frac{\prt^2}{\prt \ell^2} \Phi(\ell) \Big) \Pi(\ell) 
= \int_0^\infty \frac{d\ell}{\ell} \Phi(\ell) \Big( - \ell \frac{\prt^2}{\prt \ell^2} + \lam\ell\Big) \ell \Pi(\ell)
- \Phi(0)\Pi(0)
\eeq
where we will write the last term as\footnote{{When dealing with functions on $R_+$ we also 
have to address functions $f(\ell)$ where $f(0) \neq 0$ and for such functions, also 
for consistency  with Laplace transformations of $f(\ell)$ to be considered below, the 
$\delta$-function has to satisfy $\int_0^\infty \delta(\ell) f(\ell) = f(0)$.} }
\beq\label{a20b}
 -\Phi(0)\Pi(0) = -\int d \ell \, \del (\ell) \Pi(\ell) = 
  -\int \frac{d \ell}{\ell} \, \del (\ell) \ell \Pi(\ell)=H_{\rm tad} \quad {\rm since} \quad \Phi(0) = \Phi_0 =1.
 \eeq
Summarizing we obtain
\bea\label{a21}
H^\dg_{\text{fp}} &=& H_{\rm sft} = H_{\rm ki} + H_{\rm tad}  
-g \int_0^\infty\!\!\! \!d\ell' \int_0^\infty\!\!\! \! d\ell'' \Phi(\ell') \Phi(\ell'') (\ell'+\ell'')\Pi(\ell'+\ell")   
\nonumber\\
&&
\hspace{3cm}
-\frac{g}{N^2} \int_0^\infty\!\!\! \! d\ell' \int_0^\infty \!\!\! \!d\ell'' \Phi(\ell'+\ell') \ell'\Pi(\ell') \ell'' \Pi(\ell''),
\eea
where $H_{\rm ki}$ denotes the quadratic part of $H^\dg_{\text{fp}} $ that survives when 
$g =0$ and where $H_{\rm tad}$ denotes the linear tadpole term \rf{a20b}. {
We have 
\beq\label{a22}
 H_{\rm ki} =\int_0^\infty \frac{d \ell}{\ell} \Phi(\ell) \,\CH(\ell)\, \ell \Pi(\ell), \quad 
 \CH(\ell) = -\ell \frac{d^2}{d \ell^2} + \lam \ell.
\eeq
$\CH(\ell) $ is an Hermitian operator on $L^2(R_+)$ if we use the measure $d \ell/\ell$,
and it is the Hamiltonian that describes the propagation of a one-dimensional universe 
in the CDT theory where universes cannot split or join.

$H^\dg_{\text{fp}}$ is identical to the GCDT string field theory Hamiltonian found 
in \cite{alwwz} provided we 
identify $\Phi(\ell)$ with the creation operator $\Psi^\dg(\ell)$ of a spatial universe of length 
$\ell$ (with one marked point) from the so-called Fock vacuum $|0\ra$ 
introduced in the GCDT string field theory (see 
\cite{aw} for details) and $\ell \Pi(\ell)$ with the corresponding GCDT string field theory annihilation operator $\Psi(\ell)$ that annihilates a universe of length $\ell$ (with one marked point) 
and leaves us with the Fock vacuum. Finally one should identify $1/N^2$ 
with the GCDT coupling constant $G$ that describes the change 
in worldsheet topology, and that is of course precisely the role of $1/N^2$ in the 
large $N$ expansion of the matrix model \rf{j0}. This is the reason we in 
\rf{a21} wrote $H_{\rm fp}^\dg = H_{\rm sft}$ and we will use that notation below. 

 {It should be emphasized 
that the interaction between spatial universes, the terms multiplied by $g$ in \rf{a21},   
comes entirely from the Hermitian
matrix Laplacian in \rf{a1}. From the viewpoint of the stochastic Langevin equation  \rf{a3}
leading to the Fokker-Planck Hamiltonian we can then say that this interaction 
comes entirely from the random noise term. This was precisely the ingenious observation 
made in \cite{kawai4}, but in addition to the situation in \cite{kawai4} we can also
say that  the non-trivial free propagation of a spatial universe (the $g=0$ limit) comes 
entirely from the drift term in the stochastic equation \rf{a3}. }

In eq.\ \rf{a21}  $H_{\text{sft}}$ is expressed in terms of the $U(N)$ invariant variables 
$\Phi(\ell)$ and $\Pi(\ell)$. Using eqs.\ \rf{a11}-\rf{a17} it is straight forward
to express $H_{\text{sft}}$ in terms of the variables $\tPhi(z)$ and $\tPi(z)$ or 
in terms of the variables $\Phi_n$ and $\Pi_n$. Details of this transformation 
can be found in \cite{aw} and we list the results in Appendix 2.

The main difference between the GCDT string field theory studied in \cite{alwwz}, and the string field theory related to the double scaling limit of matrix models, as studied in 
\cite{kawai1,kawai2,kawai3}, is that 
the GCDT string field theory directly is a continuum theory {\it and} that it has a 
``kinetic'' term $H_{\rm ki}$ describing the propagation of a ``free'' string in the $g \to 0$ limit.
This allows us to understand in a simple and physical  way the Hilbert space on which 
 $H_{\text{sft}}$ acts. We now turn to this description and {we should 
 emphasize again that the Hilbert space we consider is much smaller than 
 the Hilbert space on which $H_{\rm fp}$ acts since we restrict ourselves to the 
  space of functions invariant under unitary conjugation.}
 \footnote{{In the seminal work 
 \cite{jevicki2} one finds considerations somewhat related to our description below. The $U(N)$ 
 invariant operators used there correspond to our $\Phi_n$s, and the formal Hilbert space 
 considered there is spanned by the eigenfunctions to  the matrix Laplacian \rf{a20}, and they
 can be related to the character functions of $U(N)$. However, our starting point is the 
 limit $g \to 0$ where the Laplacian drops out of our $H_{\rm fp}$, so we found it more
 convenient and relevant to start the construction of the Fock-space from the eigenstates 
 related to the ``free'' CDT Hamiltonian $H_{\rm ki}$ given by \rf{a22}.}}

\section{The Fock space}\label{fockspace}

As mentioned $ \CH(\ell)$
can be viewed as  a ``single particle'' Hamiltonian that is 
Hermitian on the positive real axis if we use the measure $d\ell/\ell$
 and    \rf{a21} now allows a standard many-body Hamiltonian interpretation. 
Eigenvalues and eigenfunctions of the single
particle Hamiltonian can be found
\beq\label{j21}
\CH \, f_n (\ell) = E_n f_n(\ell), \quad E_n = 2n \sqrt{\lam}, \quad 
 f_n(\ell) = \frac{2\sqrt{\lam}\, \ell}{\sqrt{n}} \, L^{1}_{n-1}( 2 \sqrt{\lam} \ell)  \e^{-\sqrt{\lam} \ell},
 \quad n> 0, 
\eeq
where $L^m_n(x)$ denotes the so-called associated Laguerre polynomials\footnote{We follow
the notation of Gradshteyn and Ryzhik, i.e.\ use 
$L^\al_n(x) = \frac{e^x}{n! x^\al} \frac{d^n}{dx^n} (e^{-x}x^{n+\al})$.}.
In a many-body theory one would then introduce the Fock space, built on the single 
particle Hilbert space, by writing 
\beq\label{j22}
\Psi^\dg(\ell) = \sum_n a^\dg_n f^*_n(\ell), \quad \Psi(\ell) = \sum_n a_n f_n(\ell), \quad
[a_n,a^\dg_m] = \delta_{n,m},
\eeq
where $a^\dg_n$ and $a_n$ are creation and annihilation 
operators for particles in eigenstates $f_n(\ell)$.  
Using the orthonormality of $f_n(\ell)$ wrt the measure $d\ell/\ell$ we obtain
\beq\label{j23}
[\Psi(\ell), \Psi^\dg(\ell')] = \ell \delta(\ell -\ell').
\eeq
The Fock vacuum  $|0\ra$ and the single particle states $| f_n\ra$ corresponding 
to the eigenstates solutions \rf{j21} are now defined by 
\beq\label{j23a}
a_n  |0\ra =0, \quad a_n^\dg |0\ra = |f_n\ra, \quad n > 0,
\eeq
and if we define the states $|\ell\ra$ and $\la \ell | $ by 
\beq\label{j24}
|\ell\ra = \Psi^\dg(\ell) |0\ra ,\quad   \la \ell | =\la 0 | \Psi(\ell),
\eeq
we obtain from \rf{j22}-\rf{j23a} 
\beq\label{j24a}
\la \ell' | \ell \ra = \ell \del(\ell - \ell'), \quad  \la \ell | f_n\ra = f_n(\ell), 
\quad \la f_n | \ell \ra= f_n^*(\ell).
\eeq

It is now natural to make the identification:
\beq\label{j25}
\Psi^\dg(\ell) \equiv \Phi(\ell), \quad \Psi(\ell) \equiv \ell \Pi(\ell).
\eeq
 With this identification \rf{a21} becomes a many-body Hamiltonian where the 
 ``free'' particles are propagated in time by the Hamiltonian $\CH(\ell)$, and where the cubic 
 terms provide interactions where two particle can annihilate into one and one particle 
 can split into two. The ``particles''  are then spatial universes with spatial volume $\ell$ and wave functions $f_n(\ell)$, and the interaction between different universes are such 
 that the spatial volume is preserved:
 \bea\label{j26}
 | \ell_1\ra \otimes |\ell_2\ra & \to& 
\int\int  d\ell_1' d\ell_2' \;\Psi^\dg(\ell'_1+\ell'_2) \Big(\Psi(\ell'_1) \Psi(\ell'_2) | \ell_1\ra \otimes |\ell_2\ra\Big)\nonumber \\
& =& 
\ell_1\ell_2\Psi^\dg(\ell_1+\ell_2) |0\ra = \ell_1\ell_2   | \ell_1+\ell_2\ra,
  \eea
   \bea\label{j26a}
 | \ell_1+\ell_2\ra &\to& 
\int\int d \ell'_1 d \ell_2'\;\Psi^\dg(\ell'_1) \Psi^\dg(\ell'_2)   \Big( \Psi(\ell'_1+\ell'_2)  | \ell_1+\ell_2\ra\Big) \nonumber \\
&=& 
(\ell_1+\ell_2)\Psi^\dg(\ell_1)\Psi^\dg(\ell_2) |0\ra =   (\ell_1+\ell_2) | \ell_1\ra \otimes |\ell_2\ra .
  \eea
 In this way \rf{a21} represents the Hamiltonian of a {\it multiverse theory}.   From  \rf{j22} we have 
  \beq\label{j27}
 a_n^\dg =  \int_0^\infty \frac{d\ell}{\ell}\, f_n(\ell) \,\Psi^\dg(\ell), \qquad 
 a_n = \quad  \int_0^\infty \frac{d\ell}{\ell} \, f^*_n(\ell)\,\Psi(\ell),
  \eeq
 and \rf{a12}-\rf{a14} allow us to express $a_n$ in terms of $\tPi(z)$ or $\Pi_n$ and 
  $a_n^\dg$ in terms of $\tPhi(z)$ or $\Phi_n$. 
  
 The single universe Hamiltonian $\CH$ describes the propagation of a spatial universe,
 starting out with length $\ell$. The spatial universe has a marked point.  Thus the amplitude for a  spatial universe
 starting out  with length $\ell_0$ at $t=0$ and ending with length $\ell$ at $t$ 
 will be given by 
 \beq\label{b1}
 G_{\rm cdt}(\ell_0,\ell;t)   = \la \ell | \, \e^{-t \CH} | \ell_0\ra = 
 \la 0| \Psi(\ell)  \e^{-t H_{\rm ki}} \Psi^\dg(\ell_0) |0\ra,
 \eeq
 where the last equality follows from
 \beq\label{b1a}
  \e^{-t H_{\rm ki}} \Psi^\dg(\ell_0) = \e^{-t \CH} \Psi^\dg(\ell_0) \e^{-t H_{\rm ki}} ,
  \quad  H_{\rm ki} | 0\ra = 0.
  \eeq
 The amplitude $G(\ell_0,\ell;t) $ is precisely the CDT amplitude for the 
 propagation of a spatial loop and it  was calculated in \cite{al1}. It satisfies the composition law
 \beq\label{b2}
 G_{\rm cdt}(\ell_0, \ell,t_1+t_2) = \int_0^\infty \frac{d\ell'}{\ell'} 
 G_{\rm cdt}(\ell_0, \ell';t_1) G_{\rm cdt}(\ell', \ell,t_2).
 \eeq
 We can choose whether to mark or not mark the ``exit" loop labelled by $\ell$ and the same 
 with the ``entrance" loop labelled by $\ell_0$. If both entrance and exit loops are not marked 
 the corresponding creation and annihilation operators will be 
 $\hPsi^\dg(\ell)=\Psi^\dg(\ell)/\ell$ and $\hPsi(\ell)=\Psi(\ell)/\ell$ and we can write   
 \beq\label{b3}
 H_{\rm ki} = \int_0^\infty \ell \d \ell\; \hPsi^\dg(\ell) \; \hH (\ell) \, \hPsi(\ell), \quad
 \hH(\ell) = - \frac{d^2}{d\ell^2} \, \ell + \lam \, \ell, \quad [\hPsi(\ell),\hPsi^\dg(\ell')] = 
 \frac{1}{\ell} \delta(\ell-\ell').
 \eeq
 Again we can view $\hH(\ell)$ as an Hermitian operator on $L^2(R_+)$, but now 
 with measure $\ell d\ell$. The eigenvalues  are the same  as for $\CH(\ell)$ and 
 the eigenfunctions $\hf_n(\ell)$ are just  $f_n(\ell)/\ell$ and we can thus write
 \beq\label{b3a}
 \int_0^\infty d\ell \;f_n(\ell) \hf_m(\ell) = \del_{mn}.
 \eeq
 
 \subsection{The tadpole term}
 
 Let us discuss the disk amplitude in CDT, $w_{\rm cdt}(\ell)$, 
 and its relation to the tadpole term \rf{a20b}. 
 \beq\label{b4}
 w_{\rm cdt} (\ell) = \lim_{\ell' \to 0} \int_0^\infty dt \, \frac{1}{\ell'} \, G(\ell,\ell';t)
 = \lim_{\ell' \to 0}\frac{1}{\CH(\ell)} \del(\ell-\ell'),
 \eeq
 where we have used \rf{b1} and \rf{j24a} to perform the integration.
 The physical interpretation is  that one has a spatial universe starting at $t=0$ with 
 a marked spatial entrance loop of length $\ell$ which a time $t$ vanishes into nothing,
 i.e.\ the exit loop is unmarked with a length $\ell' \to 0$. One then integrates over all 
 times to obtain the total amplitude for the vanishing of the spatial universe.
 Using the second quantized notation this can be written as 
 \beq\label{b5}
  w_{\rm cdt} (\ell) = \lim_{t \to \infty} \la 0| \e^{-t (H_{\rm ki} + H_{\rm tad})} \Psi^\dg(\ell) |0\ra.
  \eeq
 The physical interpretation is that while $H_{\rm ki}$ can evolve $\Psi^\dg(\ell) |0\ra$ to 
 any state $\Psi^\dg(\ell')|0\ra$ this part will not contribute to the amplitude \rf{b5}
 since $\la 0 |  \Psi^\dg(\ell') =0$. We need an operator $\Psi(\ell')$ to multiply $\la 0|$ to 
 obtain something different from zero. This is provided by $ H_{\rm tad}$ that 
 is equal to $\hPsi(0)$, i.e.\ it creates exactly an exit loop with 
 no marked point and of length zero and this can happen at any time $t' \leq t$.
 More precisely, using \rf{j23} one obtains
 \beq\label{b6}
 \e^{-t (H_{\rm ki} + H_{\rm tad})} \Psi^\dg(\ell) = \left[\e^{-t \CH(\ell)} \Psi^\dg(\ell) + 
 \frac{1}{\CH(\ell) }\Big( 1 - \e^{-t \CH(\ell)}\Big) \del(\ell)\right] \e^{-t (H_{\rm ki} + H_{\rm tad})} ,
 \eeq
 and thus 
 \beq\label{b7}
 \la 0|  \e^{-t (H_{\rm ki} + H_{\rm tad})} \Psi^\dg(\ell) | 0\ra = 
 \frac{1}{\CH(\ell) }\Big( 1 - \e^{-t \CH(\ell)} \Big)\del(\ell).
 \eeq
 In the limit $t \to \infty$ we then obtain \rf{b4} since all eigenvalues $E_n$ of 
 $\CH(\ell)$ are positive and the eigenfunctions $f_n(\ell)$ constitute a complete set
 on $R_+$ with measure $d\ell/\ell$.
 We emphasize that this will be true more 
 generally. If we start out with a number of entrance loops and we allow them to join and split
 using the full string field Hamiltonian, the so-called multiloop amplitude, where one calculates 
 the amplitude where $n$ spatial universes with marked points and lengths 
 $\ell_1, \ldots, \ell_n$ start out at $t=0$\footnote{One can relax the condition that they start 
 at the same time, see \cite{alwwz} for a detailed discuss when $n=2$.}, evolve in time, interact and where  eventually 
 everything vanishes into the vacuum, will be given by
 \beq\label{b8}
 w(\ell_1, \ldots, \ell_n) = \lim_{t \to \infty}
 \la 0| \e^{-t H_{\rm sft} } \Psi^\dg(\ell_1) \cdots \Psi^\dg(\ell_n)|0\ra,
 \eeq
 where the tadpole term will take care of the termination of the history of various universes
 at various times.
 
 Let us finally calculate $w_{\rm cdt} (\ell)$. We use that the eigenfunctions of $\CH(\ell)$ constitute
 a complete orthonormal set of functions of $L^2(R_+)$ with measure $d\ell/\ell$:
 \beq\label{b9}
 \frac{1}{\CH(\ell)} \del (\ell-\ell') =  \frac{1}{\ell'} \sum_{n=1}^\infty f_n(\ell')\frac{1}{E_n} f_n(\ell),
 \eeq
 and that  $f_n(x)/x \to 2 \sqrt{\lam n} $ for $x \to 0$:
 \beq\label{b10}
\lim_{\ell' \to 0}  \frac{1}{\CH(\ell)} \del (\ell-\ell') = 2 \sqrt{\lam} \,\ell\,
\e^{-\sqrt{\lam} \ell} \sum_{n=1}^\infty\frac{1}{n} L_{n-1}^{1} (2\sqrt{\lam} \ell) = \e^{-\sqrt{\lam} \ell},
\eeq
where the last equality sign in \rf{b10} can be derived using  
the generating function for $L_{n-1}^{1}(x)$.
%\beq\label{b11}
%\e^{- \frac{yx}{1-y}} = \sum_{n=0}^\infty y^n L_n^{-1}(x) \quad {\rm which~implies} \quad
%0 =1+\sum_{n=1}^\infty L_n(x) \quad {\rm for} \quad y \to 1^-.
%\eeq
 To summarize:
 \beq\label{b12}
 w_{\rm cdt} (\ell) = \e^{-\sqrt{\lam} \ell} \quad {\rm and}  \quad \CH(\ell) w_{\rm cdt} (\ell) = 0.
 \eeq
 Thus $w_{\rm cdt} (\ell)$ formally corresponds to the eigenvalue 0 for $\CH$ and it is then natural 
 to view $w_{\rm cdt} (\ell)$ as the wave function of the universe. However,
 it is not normalizable wrt to measure $d\ell/\ell$  (and should thus not be included in the 
  set of functions $f_n(\ell)$). Finally the Laplace transform of $w_{\rm cdt} (\ell)$ is 
 \beq\label{b13}
 \tw_{\rm cdt}(z) = \int_0^\infty d\ell \, \e^{-z \ell} w_{\rm cdt} (\ell) = \frac{1}{z+ \sqrt{\lam}}.
 \eeq
 This is seen to be the limit $g \to 0$ of the disk amplitude \rf{j3}. We will return to 
 the discussion of \rf{j3} when $g \neq 0$ and we will not be constrained to the one-universe 
 part of the Fock space.  
 
 \subsection{From $\bm{L^2(R_+)}$ to $\bm{H^2(D)}$}
 
 As we have mentioned, the Laplace transformation maps $L^2(R_+)$ 
 unitarily to the Hardy space $H^2(D)$ of holomorphic functions with the scalar 
 product defined by \rf{j7}. The string field Hamiltonian $H_{\rm sft}$ given by \rf{a21} is 
 then mapped to the corresponding string field Hamiltonian \rf{j17} expressed in 
 terms of the holomorphic operators $\tPhi(z)$ and $\tPi(z)$. 
 Let us here concentrate on the quadratic part and compare with $\CH(\ell)$ and 
 $\hH(\ell)$. By Laplace transformation we obtain
 \beq\label{b14}
 \CH(\ell) f_n(\ell) = E_n f_n(\ell) \to -\frac{d}{dz}\Big( (-z^2 + \lam) \tf_n(z)\Big) - f_n(0)= E_n \tf_n(z).
 \eeq
 Since $f_n(0) =0$ we obtain:
 \beq\label{b15}
  \tilde{\CH}(z) \tf_n(z) = E_n \tf_n(z), \quad  \tilde{\CH}(z)=  -\frac{d}{dz} (-z^2 + \lam), \quad 
  \tf_n (z) =  2 \sqrt{\lam \,n} \, \frac{(z-\sqrt{\lam})^{n-1}}{(z+\sqrt{\lam})^{n+1}}, \quad n=1,2,\ldots,
 \eeq
 a result that could of course be obtained by direct Laplace transformation of $f_n(\ell)$.
 A similar analysis can be performed for $\hH(\ell)$ and $\hf_n(\ell)$ and one obtains 
 \beq\label{b16}
 \tilde{\hf}_n(z) = \frac{1}{ \sqrt{n}} \Big( 1 - \frac{(z-\sqrt{\lam})^n}{(z+ \sqrt{\lam})^n}\Big),
 \quad  n=1,2,\ldots.
 \eeq
 The functions $\tf_n(z)$ and $\tilde{\hf}_n(z)$ are holomorphic except at $z = -\sqrt{\lam}$,
in agreement with the fact that in the limit $g \to 0$ the cut \rf{j3a} shrinks  to a point $-\sqrt{\lam}$.
They are also square integrable along the imaginary axis and they thus belong to $H^2(D)$.
As a consequence we have from \rf{j7} and \rf{b3a}
\beq\label{b17}
\int_0^\infty d \ell \; f_m(\ell) \hf_n(\ell) = 
\int_{-i\infty}^{i\infty} \frac{dz}{2\pi i} \; \tf_m(z) \, \tilde{\hf}_n(-z) = \del_{mn}.
\eeq
If we want the transformation involving only the functions being square integrable 
with measure $\ell d \ell$ one obtains
\beq\label{b17}
 \int_0^\infty  \ell d \ell \; \hf(\ell) \hf'(\ell) = 
 \int_{-i\infty}^{i\infty} 
 \frac{dz}{2\pi i} \;\tilde{\hf}(z) \prt_z \tilde{\hf}'(-z).
 \eeq 
 Using this scalar product on $H^2(D)$ one can show that the Laplace transform of 
 $\hH(\ell)$ indeed is a Hermitian operator despite that it contains a term
of the form $(z^2 -\lam) \prt_z$.  
 
 \section{Beyond the $\bm{g =0}$ limit}\label{beyondg0}
 
 The string field theory allows us to calculate amplitudes like 
 \beq\label{b18}
 \la 0 | \Psi(\ell'_1)\cdots \Psi(\ell'_m) \; \e^{-t H_{\rm sft}} \Psi^\dg(\ell_1)\cdots \Psi(\ell_n) |0\ra
 \eeq
 perturbatively in the coupling constant $g$. This has already been done in a few 
 cases in \cite{alwwz}.
 However, a non-perturbative calculation in $g$ can be performed in the large $N$ limit
 if we consider the propagation of a single loop, i.e.\ starting out with a loop of length $\ell$ at 
 time zero and ending with a loop of length $\ell'$ at time $t$. Firstly, remarkably, we can 
 calculate the disk amplitude $w_0(\ell)$ just from the knowledge of the free theory, i.e.\ plain
 CDT. The reason is the following: the disk amplitude $w_0(\ell)$ can be viewed as a loop
 of length $\ell$ propagating and branching to several universes that themselves propagate forward
 in time and can branch, but in the large $N$ limit none of these can ever join. Thus, at the first 
 time there is a branching, a spatial universe of length $\tilde{\ell}$ will branch into two 
 universes with lengths $\ell'$ and $\ell''$ such that $\ell'+\ell'' = \tilde{\ell}$. After that 
 the amplitudes for these two universes will be $w_0(\ell')$ and $w_0(\ell'')$. We thus have to integrate over the time $t$ when the first branching happens, and in addition over 
 the lengths $\ell'$ and $\ell''$ of the spatial lengths of the branching universes.
 Further we have to take into account that the branching will never happen, in which case
 we just get a contribution $w_{\rm cdt}(\ell)$. In total we can write:
 \beq\label{b19}
 w_0(\ell) = w_{\rm cdt}(\ell) + 
 g \int_0^\infty dt \int_0^\infty d\ell' \int_0^\infty d\ell''\,G_{\rm cdt}(\ell,\ell'+\ell'';t) w_0(\ell')w_0(\ell'').
 \eeq
Since the last term is a convolution it is convenient to Laplace transform the 
equation and since we know $G_{\rm cdt}(z,z';t)$ and $w_{\rm cdt}(z)$ one can 
perform the integrations (see \cite{ambj} for details). One obtains a quadratic equation for 
$w_0(z)$ and if we demand it should be a holomorphic function except for a cut on the real 
axis and fall off like $1/z$ at infinity, it is uniquely determined and given by  \rf{j3}.

 Let us now turn to the calculation of a quantity {\it somewhat} similar to \rf{b18} 
 in large $N$ limit in the simple case where 
 we have a marked entrance loop and an unmarked exit loop and where we will use the 
 same idea as in the calculation of $w_0(\ell)$: If we at time $t' < t$ have an interaction
 where the universe will split in two, one of these universes will be the one eventually ending 
 up at the exit loop, while  the other universe 
 to evolve in all possible way, except that at some time, {\it which can even be larger than the $t$ 
 appearing in \rf{b18}}, all trace of it will have vanished into the vacuum. This implies that 
 the interaction term  in $H_{\rm sft}$ can be replaced by
 \beq\label{b21}
 g\Phi(\ell') \Phi(\ell-\ell') \ell\Pi(\ell) \to g\Big(w_0(\ell')\Phi(\ell-\ell') + \Phi(\ell') w_0(\ell- \ell')\Big)
 \ell\Pi(\ell),
 \eeq
 and the amplitude will be 
 \beq\label{b20}
 G_{\rm in}(\ell,\ell';t) = \la 0| \Pi(\ell') \, \e^{-t H_{\rm in}} \Phi(\ell) |0\ra,
 \eeq
 where 
 \beq\label{b21}
 H_{\rm in} = \int_0^\infty \frac{d \ell}{\ell} \, 
 \Phi(\ell)\Big( -\ell \frac{d^2}{d\ell^2} +\lam \ell\Big)\ell \Pi(\ell) 
 - 2g\int_0^\infty d\ell \int_0^\ell d\ell' \Phi(\ell') w_0(\ell-\ell')\, \ell\Pi(\ell).
 \eeq
 As emphasized, $G_{\rm in}(\ell,\ell';t)$ contains information from the future $t' > t$
 via $w_0(\ell)$.
 $H_{\rm in}$ was introduced in \cite{kawai1} in the context of non-critical 
 string theory and denoted the {\it inclusive} Hamiltonian. In our string field theory where we have 
 an explicit $g=0$ Hamiltonian and are working directly with continuum variables, the 
 interpretation is straight forward as mentioned.  
 The corresponding Hamiltonian is now quadratic but non-local and it involves the
 disk amplitude $w_0(\ell)$. However, the non-local interaction 
 term is a convolution term and, when Laplace transformed, it turns into a product
 of terms. Thus, changing to the variables $\tPhi(z)$, $\tPi(z)$ and $\tw(z)$
 we obtain the following inclusive Hamiltonian
 \beq\label{b22}
 H_{\rm in} = \int_{-i \infty}^{i\infty} \frac{dz}{2\pi i} \, \tPhi(z) 
 \Big(z^2- \lam -2g \,\tw_0(z) \Big) \prt_z \tPi(-z).
 \eeq
So the only change compared to the free Hamiltonian $H_{\rm ki}$ is that
$ z^2-\lam \to z^2-\lam -2g \tw_0(z)$. Since we know $\tw_0(z)$ 
and $\tilde{G}_{\rm cdt}(z,z';t)$, the Laplace transform of  $G_{\rm cdt}(\ell,\ell';t)$,
we can actually calculate the Laplace transform $\tilde{G}_{\rm in}(z,z';t)$ of $G_{\rm in}(\ell,\ell';t)$.
It can be expressed in terms of elementary functions (see \cite{ambj} for details).

One might feel that a concept like the induced Hamiltonian $ H_{\rm in}$ is very unnatural 
since it involves $w_0(\ell)$ that contains information from the future. However, in a time-reversed
picture we have a scenario where ``our'' universe propagates forward in time, but rather 
that emitting ``baby universes'' it will now absorb other universes as time progresses.
These universes could in principle have been created long before ``our'' universe was created. 
So in this context the concept of an inclusive Hamiltonian is quite natural and it has indeed 
been used in a minisuperspace model to explain the exponential expansion of 
the {spatial} volume of our universe as function of cosmic time without the need of 
a cosmological constant \cite{aw2,aw3,aw4}.

As a final use of $H_{\rm sft}$ let us return to  \rf{a10a} and use this equation for the observable 
${\cal{O}} = \Phi(\ell)$. From the formulas \rf{a18}-\rf{a20} we can calculate the action 
of $H_{\rm sft}$ on $\Phi(\ell)$, recalling \rf{a11} which states that 
$\la 0|\Pi(\ell') \Phi(\ell)| 0\ra = \del(\ell'-\ell)$.
One then obtains after some calculation
\beq\label{b23}
\left( - \ell \frac{\partial^2}{\partial \ell^2} + \lambda \ell \right) \la \Phi(\ell) \ra
-g\ell \int^{\ell}_{0}d\ell'\ \langle \Phi (\ell - \ell') \, \Phi (\ell') \rangle= 0,
\eeq
where $\la {\cal{O}}\ra$ denotes the usual matrix integral calculated for the 
observable ${\cal{O}}$. Let us Laplace transform eq.\ \rf{b23}:
\beq\label{b24}
\frac{\prt}{\prt z} \Big[ (\lam - z^2)  \la \tPhi(z) \ra - g \langle \tPhi(z)^2 \rangle
\Big] +   \la \Phi(0) \ra =0, \quad {\rm where} \quad  \la \Phi(0) \ra = 1 .
\eeq
As we have already remarked, eq.\ \rf{a10a} is just a Dyson-Schwinger equation for 
the matrix model and since we have 
\beq\label{b25}
\la \Phi(z)^2 \ra = \la \Phi (z) \ra^2 + \frac{1}{N^2} \la \Phi(z)^2 \ra_{\rm con},
\eeq
where $\la \Phi(z)^2 \ra_{\rm con}$ denotes the connected part of the correlator, \rf{b24}
is just the standard loop equation for matrix models, where one, in order to calculate 
$\la \Phi(z)^2 \ra_{\rm con}$  as an expansion in $1/N^2$,  has to include the two-point function,
and then the three-point function etc. 

However, in the large $N$ limit we obtain a closed equation 
\beq\label{b26}
 (\lam - z^2)  \tw_0(z) - g \tw_0(s)^2
+   z + c =0, \qquad \tw_0(z) \equiv \lim_{N \to \infty}\la \Phi(z) \ra,
\eeq
and by requiring  the usual holomorphic properties of $\tw_0(z)$, the constant $c$ is
uniquely determined and the solution is precisely  $\tw_0(z)$ from \rf{j3}, i.e.\ the large 
$N$ limit of the disk amplitude.

Finally, if we view the $1/N^2$ expansion just as a  rearrangement of the matrix integral 
calculated for any $N$ by a suitable analytic continuation of the 
matrix integral (to define it in the first place), 
where the powers of $1/N^2$ come from  contraction of matrix indices, we can 
view  eqs.\ \rf{b23} and \rf{b24} as valid for any $N$. Then we can obtain a 
closed equation not only in the $N = \infty$ limit, but also in the other extreme limit,
namely $N=1$. For $N=1$ we have $\Phi(\ell-\ell') \Phi(\ell') = \Phi(\ell)$, and 
thus eq.\ \rf{b23} becomes
\beq\label{b27}
\CH_{N=1} (\ell) w(\ell) =0, \qquad \CH_{N=1}(\ell) = 
 - \ell \frac{\partial^2}{\partial \ell^2} + \lambda \ell -g\ell^2, \qquad w(\ell) \equiv \la \Phi(\ell) \ra.
\eeq
The solution to this equation is \cite{allgenus}
\beq\label{b28}
w(\ell) = 
\frac{ {\rm Bi}\Big(\frac{\lam}{g^{2/3}} - g^{1/3} \ell\Big)}{ {\rm Bi}\Big(\frac{\lam}{g^{2/3}}\Big)},
\eeq
where { Bi} denotes the Airy function of the second kind. The solution has been chosen such that 
in the limit $g \to 0$ it reduces to the CDT function $w_{\rm cdt}(\ell) = \e^{-\sqrt{\lam} \, \ell}$.
By a Laplace transformation one can find $\tw(z)$ and it has a small $g$ expansion
\beq\label{b29}
\tw(z) = \frac{1}{z+ \sqrt{\lam}} + \frac{g}{\lam^{3/2}} \, 
\frac{ \sqrt{\lam} z +3 \lam}{4(z + \sqrt{\lam})^3}
+ O\Big( \Big(\frac{g}{\lam^{3/2}}\Big)^2\Big).
\eeq
The expansion \rf{b29} in powers of $g$ is precisely the perturbative expansion encountered 
in \cite{alwwz} and it will result in increasing powers of $1/(z + \sqrt{\lam})$ coming from 
the eigenfunctions $\tf_n(z)$ of $\tilde{\CH}(z)$, given by \rf{b15}. Thus one has 
a perturbative expansion of $\tw(z)$ that preserves the holomorphic structure of CDT, 
and similar in a perturbative expansion of $w(\ell)$, it will decay exponentially like 
$\e^{-\sqrt{\lam} \ell}$ to all finite order, 
but when summing over all genera non-perturbative effects will appear and it is seen that $w(\ell)$
given by \rf{b28} does not decay exponentially. The behavior changes for 
$  \sqrt{\lam}\, \ell > \lam^{3/2}/g$ where the Airy function will behave as $\ell^{-1/4}$. 

One can also analyse the energy spectrum of  $\CH_{N=1}(\ell)$. We refer to \cite{asw}
for details, but the result is that there is a discrete energy spectrum which for small $g$ 
and small $E_n$ is 
close to the $\CH(\ell)$ spectrum, but will start to differ when 
$E_n > \sqrt{\lam}/(g/\lam^{3/2})$. In addition the  eigenfunctions will start to behave differently for 
$\sqrt{\lam} \ell > \lam^{3/2}/g$ precisely as was the case for $w(\ell)$. Contrary to  $w(\ell)$ they
are normalizable functions wrt the measure $d\ell/\ell$, 
but for each of them $\la \ell \ra_{E_n} = \infty$ because for  large $\ell$ the 
eigenfunctions fall off like $\ell^{-1/4}$, like  for $w(\ell)$. 
Thus there is a radical change
thanks to infinite genus contributions: if only finite genus corrections are included one has 
$\la \ell \ra_{E_n} \approx \sqrt{\lam}$.

\section{Finite N}\label{finite-n}

Above we have been working in the context of the $1/N^2$ expansion of the matrix model
\rf{j0}. Such a systematic expansion, e.g.\ using the loop equations can be found \cite{ackm}
(or in more detail in \cite{eynard}). Since the matrix integrals (expanded around a Gaussian
integral) are basically an enumeration
of a certain class of graphs (see \cite{book}) the $1/N^2$ expansion is just an ordering 
of these graphs according to their topology and after having used the parameter 
$1/N^2$ to order the graphs, we are free to put it to any value. In this way we can 
view it as a coupling constant related to the topology of the graphs. This is precisely
how the coupling constant $G$ was introduced in GCDT string field theory\footnote{In the GCDT
string field theory a coupling constant $g$ multiplies the term where a string can split in two, while the coupling constant in front of the term where two strings join is written as $G\cdot g$.}, and this 
is why we identified the $1/N^2$ in the matrix model \rf{j0} with the string field theory 
coupling constant $G$. However, the $1/N^2$ expansion is only an asymptotic expansion,
so to actually perform the summation of the series  one needs additional information.
We will not address this  resummation problem\footnote{The resummation problem has
developed into a whole subfield under the label ``resurgence'' (see \cite{resurgence} for a 
discussion).},
but one way to partly circumvent it is to study the matrix integrals for finite $N$\footnote{Some 
aspects of matrix models for finite $N$ and the associated the Fokker-Planck Hamiltonian
were   studied in \cite{sy}. The starting point was eqs.\ \rf{a10a} and \rf{a10b} for 
finite $N$, but eventually the authors were
more interested in the double scaling limit where $N$ goes to infinity.}. 
The $N=1$ result discussed above is precisely of this nature. The one-dimensional
integral is formally ill defined. By contour deformation away from the positive 
real axis to $e^{\pm i\pi/3} x$ one obtains two contours $C_{\pm}$
where the integral is convergent and
\beq\label{e0}
z_{\pm}(\lam,g) = \int_{C_\pm} dz \; \e^{-\frac{1}{g}\big(\lam z -\frac{z^3}{3}\big)} = 
\pi g^{1/3} \left({\rm Bi}\Big(\frac{\lam}{g^{2/3}}\Big) \pm i{\rm Ai}\Big(\frac{\lam}{g^{2/3}}\Big)\right).
\eeq
For small $g$ the Ai contribution vanishes as $e^{-\frac{2}{3} \frac{\lam^{3/2}}{g}}$ and we 
can either view it as a non-perturbative small contribution compared to the Bi contribution or 
take the sum which leads to a real ``partition function'' $z(\lam,g) = z_+(\lam,g) + z_-(\lam,g)$ 
and we can use it to calculate
\beq\label{e0a}
w(\ell) = \frac{1}{z(\lam,g)}  \int dx \; \e^{- \frac{1}{g} \big(\lam x -\frac{x^3}{3}\big)} \; e^{\ell x} =
 \frac{{\rm Bi} \Big(\frac{\lam -g\ell}{g^{2/3}}\Big)}{ {\rm Bi}\Big(\frac{\lam}{g^{2/3}}\Big)},
 \eeq
 where it is understood that we make the same contour deformations as in \rf{e0}. This is 
 of course  the result \rf{b28}. One can choose to solve  eq.\ \rf{b27} as a perturbation 
 series in $g$ as discussed above. It will then be an asymptotic series where the coefficients 
 grow factorially,  and by actually solving the 
 differential equation we are summing the asymptotic series to all orders (it is a standard 
 way to sum asymptotic series). By putting $N =1$ and then calculating, we can
  no longer disentangle the contributions from different topologies.

In Appendix 1 we discussed how to obtain a modified Fokker-Planck Hamiltonian, 
$H_{\rm mod}$, given by \rf{d10}. It seems better behaved than $H_{\rm fp}$, in the sense 
that it has an ordinary potential that is  bounded from below on the whole $\psi_{ij}$ space, and
the Hamiltonian  is Hermitian and it makes perfect sense even for finite $N$. 
Thus we can seemingly avoid the ambiguities related to the contour deformations discussed 
above. Let us first discuss this construction in the most extreme case, $N=1$.
Our starting point is as above $S(x)=\lam x- x^3/3$ and we find
\beq\label{z1}
H_{\rm fp} = \frac{d}{dx} \Big( -g \frac{d}{dx} - (\lam-x^2)\Big), \qquad 
H_{\rm fp}^\dg =  \Big( -g \frac{d}{dx} + (\lam-x^2) \Big)\frac{d}{dx}, 
\eeq
\beq\label{z2}
H_{\rm mod} = -g \frac{d^2}{dx^2} + \frac{1}{4g} (x^2-\lam)^2 + x = R^\dg R, \quad 
R = \sqrt{g} \frac{\prt}{\prt x} + \frac{1}{2\sqrt{g}}\frac{\prt S}{\prt x}
\eeq
Further we have formally
\beq\label{z3}
H_{\rm fp} = \e^{-S/2g} H_{\rm mod} \e^{S/2g}, \qquad 
H_{\rm fp}^\dg = \e^{S/2g} H_{\rm mod} \e^{-S/2g},
\eeq
 assuming the $x$ is real. Again, formally $H_{\rm fp}$ and $H_{\rm mod}$ will have the same eigenvalues $E_n$ if we leave aside the question of whether the eigenfunctions are 
 normalizable, and their eigenfunctions will be related by 
\beq\label{z4}
f_{E_n}^{({\rm fp})} (x) = \e^{-NS(x)/2g} \, f_{ E_n}^{({\rm mod})}(x).
\eeq
However, $H_{\rm mod}$ is an ordinary self-adjoint operator on $L^2(R)$ with 
 a discrete spectrum. It is positive semi-definite and its eigenfunctions will be 
 $L^2(R)$ functions that span $L^2(R)$. Thus 0 is {\it not} an eigenvalue of $H_{\rm mod}$,
 since that requires that $R f_{0}^{({\rm mod})}(x) =0$ and the solution to this equation is 
 \beq\label{z5}
  f_{0}^{({\rm mod})}(x) = \e^{-S(x)/2g}, \quad {\rm i.e.} \quad  f_{0}^{({\rm fp})}(x) =\ e^{-S(x)/g}.
  \eeq
  By construction $\e^{-S(x)/2g}$ is a formal zero eigenvalue solution to $H_{\rm mod} f_E = E f_E$,
  but it does not belong to $L^2(R)$, and it is the only zero energy solution since 
  $H_{\rm mod} = R^\dg R$ implies that $R f_0 =0$, and  $\e^{-S(x)/2g}$ is the only 
  solution to that equation. Thus $E_{\rm min} > 0$.  It is well known that one can 
  embed stochastic quantization in a supersymmetric setting (see e.g.\ \cite{super}) and 
  in  this context $E_{\rm min} = 0$ is a realization of this supersymmetry. 
  That we find $E_{\rm min} >0$
  is thus a manifestation that supersymmetry in the present case is broken, this breaking 
  being caused by the action $S$ being such that $\e^{-S/2g}$ is not normalizable. 
  However, for small $g$ the lowest eigenvalue $E_{\rm min}$ is  close to zero, as 
  can be seen by the following calculation: for small $g$ it is a good approximation 
  to expand the quartic potential around the minimum and keeping only the quadratic term:
  \beq\label{z6}
  V(x) =  \frac{1}{4g} (x^2-\lam)^2 + x = \Big(\frac{ {g}}{4x_{\rm min}^2} + x_{\rm min} \Big) +
  \frac{1}{g} \Big(\lam -\frac{3g}{2x_{\rm min}}\Big) (\Delta x)^2 + O \big((\Delta x)^3 \big)
 \eeq
where 
 \beq\label{z7}
 x_{\rm min}^3 - \lam x_{\rm min} + g =0, \quad {\rm i.e.} \quad 
 x_{\rm min} = - \sqrt{\lam} - \frac{g}{2\lam} + O(g^2), \quad x = x_{\rm min} + \Delta x.
 \eeq
 This leads to the following quadratic approximation for the eigenvalue equation for $H_{\rm mod}$
\beq\label{z8}
 \left(-g\frac{\prt^2}{\prt \Delta x^2 } + \frac{\lam}{g} \Delta x^2  - \sqrt{\lam}\right) 
 f^{\rm (mod)}_{E_n}(\Delta x) = E_n   f^{\rm (mod)}_{E_n}(\Delta x), 
 \quad x = x_{\rm min} + \Delta x.
 \eeq
 This is just a harmonic oscillator. Similarly, one can expand around the other minimum that 
 is just displaced upwards by $2 \sqrt{\lam}$ and we have two energy series
 \beq\label{z9}
 E_n= 2\sqrt{\lam}\big(n+\frac{1}{2}\big)- \sqrt{\lam}  \quad {\rm and} \quad 
 E'_n =   2\sqrt{\lam}\big(n+\frac{1}{2}\big)+\sqrt{\lam}, \quad n=0,1,2\ldots
 \eeq 
 So  in this quadratic approximation we see that the energy $E_0 =0$. However,
 writing the potential \rf{z6} as 
 \beq\label{z6a}
 V(x) = -\sql  + \frac{ \lam}{g}(\Delta x)^2 + \Delta V,
 \eeq
 and treating $\Delta V$ as 
 a perturbation, leads to 
 \beq\label{z6b}
 \la f_{E_0} |  \Delta V | f_{E_0} \ra =\frac{11}{16} \sql \left( \frac{g}{\lam^{3/2}} + 
 O\Big(\Big(  \frac{g}{\lam^{3/2}}\Big)^2 \Big)\right). 
 \eeq
 Tunneling between the $E_0=0$ state and 
 the $E'_0= 2\sqrt{\lam}$ state will also change the $E_0$ value. In fact, it will 
 lower the value because of level repulsion. This shift  
 is very small since for small $g$ the wall between the 
 two minima is  high and the tunneling amplitude will then be
 proportional to $\e^{-\big(2\lam^{3/2}/3g\big)}$. The corresponding 
 energy shift is proportional to the square of the tunneling amplitude. To summarize: indeed
 $E_{\rm min} > 0$.
 
 More or less everything said for $N=1$ can be repeated for any finite $N$. However, 
 when $N\to \infty$ there is a subtlety that we will now discuss.
{By construction we can find the eigenvalues $E_n$ for $H_{\rm mod}$ acting on 
invariant functions  $f(\psi)=  f(\{x_k\})$, 
that only depend on the eigenvalues $x_k$ of the matrices $\psi$. In this case we have 
\beq\label{e2}
\frac{\prt}{\prt \psi_{ij}}\frac{\prt}{\prt \psi_{ji}} f(\psi)  = 
\frac{1}{\Delta^2(x)} \sum_i\frac{\prt}{\prt x_i} \Delta^2(x) \frac{\prt}{\prt x_i} f(\{x_k\}), \quad 
\eeq
where $\Delta(x)$ is the Vandermonde determinant defined by \rf{x1}. By introducing the 
function $h(\{x_i\}) = \Delta(x) f(\{x_i\})$ one obtains
\beq\label{e3}
\frac{1}{\Delta^2(x)} \sum_i\frac{\prt}{\prt x_i} \Delta^2(x) \frac{\prt}{\prt x_i} f(\{x_k\}) = 
\frac{1}{\Delta(x)} \sum_i\frac{\prt^2}{\prt x_i^2} h(\{x_k\}).
\eeq
This we can now apply \rf{e3} to the eigenvalue equation for $H_{\rm mod}$:
\beq\label{e4}
H_{\rm mod} \,f(\{x_k\}) = E_n \,f(\{x_k\}) \implies  
\sum_i \left(- \frac{g}{N}\frac{\prt^2}{\prt x_i^2} + 
\frac{N}{4g} (\lam -x_i^2)^2 +Nx_i \right) \,h(\{x_k\})= E_n \,h(\{x_k\}).
\eeq
{By choosing $h(\{x_k\}) = \prod_i h_{n_i}(x_i)$,  we can clearly find a solution 
to the eigenvalue equation for  $h(\{x_k\})$  
by solving the ordinary single particle energy eigenvalue equation in a quartic potential
\beq\label{e20}
\left(- \frac{g}{N}\frac{\prt^2}{\prt x_i^2} + V(x)
\right) h_{n_i}(x_i) = \epsilon_{n_i}h_{n_i}(x_i), \quad V(x) =\frac{N}{4g} (\lam -x_i^2)^2 +Nx_i ,
\quad
E_n = \sum_{i=1}^N \epsilon_{n_i}.
\eeq
However, since $h(\{x_i\}) = \Delta(x) f(\{x_i\})$, the Vandermonde determinant forces 
$h(\{x_i\})$ to be antisymmetric. The single ``particles" corresponding to the 
individual ``wave functions''  $h_{n_i}(x_i)$ thus behave like ``fermions'' and the 
single particle states have all to be different. Thus the lowest energy of  $H_{\rm mod}$,
the ground state energy $E_{0}$, is  the sum of the $N$ lowest energies 
$\epsilon_{n_i}$ for the single particle states. We can now solve these eigenvalues 
in the quadratic approximation, as we did in the case of $N=1$. The equation for 
$x_{\rm min}$ is the same and we obtain 
\beq\label{e5}
 \left(-\frac{g}{N}\frac{\prt^2}{\prt \Delta x^2 } + \frac{N \lam}{g} \Delta x^2  - N\sqrt{\lam}\right) 
 h_n(\Delta x) = \epsilon_n   h_n(\Delta x), \quad x = x_{\rm min} + \Delta x.
 \eeq
 In this approximation  we will see that $|\Delta x| \leq \sqrt{2g/\sqrt{\lam}}$ and in order 
that  higher order terms in $g$ and $\Delta x$ than the ones kept in \rf{e5} will not be important,
we have to assume $g/\lam^{3/2} \ll 1$. We will assume that in the following.}

{Since we now have a harmonic oscillator it follows that 
 \beq\label{e21}
 \epsilon_n = 2\sqrt{\lam} \big(n+\frac{1}{2}\big)  - N\sqrt{\lam},\qquad 
 E_{0} = \sum_{n=0}^{N-1} \epsilon_{n} =0.
 \eeq
 We have the same situation as for $N=1$. In the quadratic approximation we have 
 $E_0=0$, but we know that  the real lowest energy will 
 have $E_{\rm min} > 0$. Using lowest order perturbation theory
 to calculate the correction to quadratic approximation one obtains the 
 generalization of \rf{z6b}:
 \beq\label{e21a}
 \la f_{E_0} |  \Delta V | f_{E_0} \ra =\frac{10 N^2+1}{16} \sql \left( \frac{g}{\lam^{3/2}} + 
 O\Big(\Big(  \frac{g}{\lam^{3/2}}\Big)^2 \Big)\right).
 \eeq
 Tunneling between the neighboring wells of the quartic potential will lead to an even 
 smaller shift in energy levels than in the $N=1$ case since height of the wall changes
 from approximately $\lam^2/4g$ to $N\lam^2/4g$ while the highest single particle 
 energy level in the 
 harmonic ground state is $\eps_{N-1} =  \sql (N-1) \ll N\lam^2/4g$ as long as $g/\lam^{3/2} \ll 1$.
 Similarly the highest single particle energy level in the harmonic ground state in the 
 other  well is $\eps'_{N-1} = \sql (3N-1)$, also far below the top of the potential.
 Thus the tunneling amplitude between single particle states
 will be of the order $\e^{-N\big(2 \lam^{3/2}/3g\big)}$ and the induced energy shifts are neglectable.

The quadratic approximation  
provides a simple picture of how the cut  \rf{j3a} arises in the large $N$ limit.
The eigenfunctions $h_n(\Delta x)$ for the harmonic potential are 
\beq\label{e22}
h_n(\Delta x) = \frac{1}{\sqrt{2^n n!}} \Big(\frac{N \sqrt{\lam}}{\pi g}\Big)^{1/4} \; 
\exp \Big(\!-\frac{1}{2} \frac{N \sqrt{\lam}}{g} \Delta x^2 \Big)
H_n\Big(\Big(\frac{N \sqrt{\lam}}{g}\Big)^{1/2} \Delta x\Big).
\eeq
For $n$ not large $h_n(\Delta x)$ is located around the 0 and well inside the cut \rf{j3a},
which translated by $x_{\rm min}$ to match $x = x_{\rm min} + \Delta x$ 
is approximately $[-\sqrt{2g/\sqrt{\lam}},\sqrt{2g/\sqrt{\lam}}]$ for small $g$. 
However, when $n$ becomes large  
the behavior of $H_n(x)$ will cancel the exponential decay $\e^{-x^2/2}$ that 
dominates for low $n$ and $h_n^2(\Delta x)$ is well approximated by the classical 
probability density of the harmonic oscillator with 
energy $\epsilon_n +N\sql$ multiplied by a rapid oscillating function. 
This classical probability density is just $1/\pi \sqrt{\Delta x_{\rm turn}^2 (n)-\Delta x^2 }$,
where $\Delta x_{\rm turn} (n)$ is the turning point of the classical particle.
The larger $\epsilon_n$, the larger the classical turning point $ \Delta x_{\rm turn} (n)$. The 
largest energy $\epsilon_n$ will be for $n = N-1$ where $\epsilon_{N-1} = \sqrt{\lam}(N-1)$.
Counting from the bottom of the potential we have $\Delta \epsilon_{N-1} = 
\epsilon_{N-1}+ N \sqrt{\lam}$. At the turning point the kinetic energy is zero and we obtain
\beq\label{e23}
\Delta \epsilon_{N-1} = \frac{1}{2} \frac{2N \lam}{g} (\Delta x_{\rm turn})^2 ,  \quad {\rm i.e.} \quad
\Delta x_{\rm turn}  \approx   \sqrt{ \frac{2g}{\sqrt{\lam}}}. 
\eeq
Thus in the large $N$ limit all the $x_i$s are located within the cut \rf{j3a} except 
for very small corrections that  can also be estimated from the standard theory of 
the harmonic oscillator. One finds that the probability for the particle to be
in the classically forbidden region $\Delta x >  \Delta x_{\rm turn} (n)$ falls off 
faster than exponentially and is effectively zero for
\beq\label{e24}
\Delta x - \Delta x_{\rm turn} (n) \gtrsim\frac{\sqrt{\lam}}{N^{2/3}} \, \Big(\frac{g}{\lam^{3/2}}\Big)^{1/2},
\quad n=N-1.
\eeq
Thus, in the $N\to \infty$ limit the eigenvalues are  confined to the cut and the 
tunneling between the different wells is suppressed 
by a factor $\e^{-N\big(2 \lam^{3/2}/3g\big)}$. 
 While the use of the harmonic oscillators required $g/\lam^{3/2} \ll 1$ to be 
 reliable, we expect the picture of condensations of eigenvalues in an interval to be 
 independent of  this approximation and any breaking of $E_{\rm min} =0$ by tunneling 
 to be suppressed as well.
   } }}
 
This implies that using  $H_{\rm mod}$ to define the theory for finite $N$ and then 
taking the limit $N \to \infty$, we end up with the standard picture in the $1/N$ expansion,
namely that the eigenvalues of the $\psi$ matrices are confined to the cut \rf{j3a} and 
thus we have no problems with functions not being normalizable due to bad behavior 
for the eigenvalues going to infinity.

Unfortunately it seems that  the  picture of propagating strings has 
been obscured by the similarity transformation from $H_{\rm fp}^\dg$ to $H_{\rm mod}$,
and in this sense we have not found the transition from $H_{\rm fp}^\dg$ to $H_{\rm mod}$ 
as useful as hoped for in the context of string field theory.

\section{Conclusions}    

The multi-loop functions of the form 
\beq\label{c1}
w(z_1,\ldots,z_n) = \lim_{t \to \infty} \la 0 | \e^{-t H_{\rm sft}} \tPhi(z_1)\cdots \tPhi(z_n) |0\ra
\eeq
are exactly the kind of observables that can be calculated by matrix models and that 
was indeed the way the matrix model related to GCDT string field theory was found.
However, no time variable is related to matrix model calculations. One can introduce 
an artificial stochastic time $t$ via the Fokker-Planck Hamiltonian related to the matrix 
model potential. 
{What we have shown here is that this Fokker-Planck Hamiltonian,
when acting on functions invariant under unitary conjugation},
can be rewritten in terms of the variables $\Phi(\ell),\Pi(\ell)$ and becomes precisely 
the GCDT string field Hamiltonian. In this  way   the artificial stochastic time can be 
identified with the proper time that appears in the GCDT string field Hamiltonian. The 
Fokker-Planck Hamiltonian can be related to a stochastic Langevin equation and this equation
is related to the GCDT string field theory in a very simple and concrete way: the drift term  
 generates the ``free'' propagation of the spatial CDT universe, while the noise term 
 is responsible for the string interaction, where a string can split in two while preserving 
 the spatial volume or two spatial universes can join, again while preserving the spatial 
 volume. 
 
 {We emphasize that all considerations, including the matrix model calculations, refer 
 entirely to continuum physics. No scaling limit needs to be taken and no non-scaling terms 
 discarded. Thus the particular matrix model considered reflects some properties of continuum surfaces, maybe related to the way the Kontsevitch model also describes properties 
 of continuum surfaces, the so-called intersection indices of the surfaces, without 
 the need to take a scaling limit of the matrix model. Both models are described by cubic 
 matrix models and in this way related to generalized Airy matrix integrals, although of course 
 not identical. It seems that the matrix model \rf{j0} is related to the counting of surfaces,
 organized according to the number of local maxima one encounters starting from a point or 
 an ``entrance'' loop and then labeling  the other points according to their geodesic distance from
 the point or the entrance loop. This interpretation is relative transparent in the large $N$ limit 
 where the disk amplitude is given by \rf{j3}. It has an expansion
 \beq\label{f1}
 g \tw_0(z) = \sum_{n=0}^\infty g^{n+1} \tw^{(n)}_0(z) \qquad {\rm or} \quad 
 g w_0(\ell) = \sum_{n=0}^\infty g^{n+1} w^{(n)}_0(\ell)
 \eeq
 where $w^{(0)}_0(\ell)$ is just the CDT disk amplitude, i.e $\e^{-\sqrt{\lam} \ell}$: the spatial 
 universe propagates in proper time and at some point it vanishes. Thus there is precisely one 
 point with a maximum distance to the entrance loop and we assign the 
 coupling constant $g$ to this point. Similarly, $w^{(1)}_0(\ell)$ describes 
 the situation where a CDT spatial universe propagates, splits in two CDT universes 
 which then propagate independently and eventually vanish. Thus one has a surface with 
 two points having local maximum distances from the entrance loop and we assign the 
 coupling constant $g$ to each of the points. In the same way 
 $w^{(n)}_0(\ell)$ will describe how the entrance loop can propagate 
 forward in time, split in different ways in $n+1$ CDT universes that eventually 
 will vanish at points   that will have local maximum distances to the entrance loop.
 The string splits $n$ times, leading to a power $g^n$, but because we have multiplied 
 the disk amplitude by $g$ in \rf{f1} we can assign the $g$-factors to the local maxima.
 In the large $N$ limit all these surfaces have the same topology, that of the disk. We are 
 trying to understand if the picture outlined remains valid for higher genus surfaces.
 }
 
\section*{Acknowledgement}
We would like to thank Yuhma Asano, Hiroyuki Fuji, Masafumi Fukuma, Yukimura Izawa,
Hikaru Kawai, Kiyoharu Kawana, Tsunehide Kuroki, Takuya Matsumoto,  So Matsuura, 
Shinsuke M. Nishigaki, Jun Nishimura and  Naoki Sasakura for valuable discussions.
 The work of Y. Sato was  supported by JSPS KAKENHI Grant Number 25K07318.
The work of Y. Watabiki was supported by JSPS KAKENHI Grant Number JP25K07278. 
Generative AI tools were used solely to cross-check established knowledge and assist with minor aspects of manuscript preparation. They were not involved in the derivation of the original results presented in this work. The authors take full responsibility for the content of the manuscript.

\section*{Appendix 1} 

Let us consider the stochastic system defined by eqs.\ \rf{j0} and \rf{a3}.
The random noise is assume Gaussian, i.e. it is given by the ``partition function''
\beq\label{d1}
\int \prod_{t} D\nu(t)\, \rho[\nu], \qquad \rho[\nu] = e^{-\frac{N}{2} \int dt\ \text{tr} (\nu (t)^2)}.
\eeq
By definition we obtain $P(\psi,t)$ by solving the Langevin equation \rf{a3} for all 
$\nu(t')$ from $t'=0$ to $t'=t$ starting out at $\psi_0$ at $t'=0$,  
and weighting the paths $\psi(t')$ depending of $\nu(t')$ by \rf{d1}, i.e.\ we want to calculate
the path integral
 \beq
P(\psi, t)
= \frac{ \int \prod^{s=t}_{s=0} D\nu (s)\ e^{-\frac{N}{2} \int^{t}_{0}ds\ \text{tr} \left( \nu (s)^2 \right)} \delta (\psi - \psi(t; \psi_0))}{
\int \prod^{s=t}_{s=0} D\nu (s)\ e^{-\frac{N}{2} \int^{t}_{0}ds \text{tr} \left( \nu (s)^2 \right)}
}. \label{d1a}
\eeq
 
Using the Langevin equation \rf{a3}, we have 
\bea
\frac{1}{2}\text{tr} \left( \nu (t)^2 \right)
&= &\frac{1}{4g}  \text{tr} \left[ \left( \frac{ d \psi (t)}{d t} +  
\frac{\partial S}{\partial \psi} \Big|_{\psi = \psi (t)} \right)^2 \right] \nonumber\\
&=&
\frac{1}{4g}   \text{tr} \left( 
\left(\frac{d \psi (t)}{d t}\right)^2 
+ \left(\lambda - \psi (t)^2 \right)^2 \right) 
+ \frac{1}{2g}  \frac{d S [ \psi (t) ] }{dt} \ , 
\label{d2}
\eea
where we have used 
\beq\label{d3}
 \text{tr} \left(
\left( \frac{\partial S}{\partial \psi} \right) \biggl{|}_{\psi = \psi (t)} \frac{d \psi (t)}{dt} 
\right) = \frac{d S [ \psi (t) ] }{dt}  .
\eeq
We  want to change integration variables from the $\nu(t)$ to the $\psi(t)$ given by
solving the Langevin equation. To deal with the Jacobian of this change we 
follow the standard procedure and  introduce  unity
\beq\label{d4}
1 = \int \prod_t D\psi (t)\ \det \left( \frac{\delta \nu}{\delta \psi}  \right) \delta \left( \frac{d \psi}{dt} + \left( \frac{\partial S}{\partial \psi} \right) - \sqrt{2g} \nu  \right).
\eeq
Now we calculate
\[
\frac{\delta \nu_{ij} (t)}{\delta \Psi_{lm} (t')} 
&= \frac{1}{\sqrt{2g}} \left( 
\delta_{il} \delta_{jm} \partial_t - \delta_{il} \Psi_{mj} (t') - \delta_{mj} \Psi_{il} (t') \right) \delta (t-t')
 \notag \\
&= \frac{1}{\sqrt{2g}}  \partial_t 
\left( 
\delta_{il} \delta_{jm} \delta (t-t') 
- \theta (t-t') \left( \delta_{il} \Psi_{mj}(t') + \delta_{mj} \Psi_{il} (t') \right)
\right) \notag \\
&=: \frac{1}{\sqrt{2g}}  \partial_t M_{(ij)(lm)} (t-t')\ , \label{d5}
\]
where $\theta (t-t')$ is the Heaviside step function, satisfying $\partial_t \theta (t-t') = \delta (t-t')$
and $\theta(0) = \frac{1}{2}$.  
Therefore, we have 
\[
\ln \det \left( \frac{\delta \nu}{\delta \Psi}  \right) 
= \ln \det \left( \frac{1}{\sqrt{2g}} \right) + \ln \det (\partial_t) + \ln \det (M)\ . 
\]
A short calculation leads to 
\[\label{d6}
 \ln \det (M) = - N \int dt\ \text{tr} \left( \psi (t) \right).
\]
Using the formulae above and  inserting the unity (\ref{d4}) into eq.~(\ref{d1a}), one obtains
\beq\label{d7}
P(\psi, t)
= \mathcal{N} \int \prod_{s \in (0,t)} D\psi (s)\ e^{-{N} \int^{t}_{0}ds\ \text{tr} \left[ \frac{1}{4g} \left( \frac{d\psi (s)}{ds} \right)^2 + V [\psi (s)] \right]  - \frac{N}{2g} \int^{t}_0ds \frac{dS[\psi (s)]}{ds} } 
\eeq
where ${\mathcal{N}}$ is a normalization factor and the potential is a double-well type given by 
\[\label{d8}
V [\psi (t)] =\Tr \left(\frac{1}{4g} \left( \lambda - \psi^2 (t) \right)^2 + \psi (t) \right) . 
\]
Since we are keeping $\psi(t_0) = \psi_0$ and $\psi(t) = \psi$ fixed in 
the path integral, the surface term can be taken outside the integration and we obtain
\beq\label{d9}
P(\psi, t) = 
e^{- \frac{N}{2 g} S[\psi]}\la \psi | \e^{-t H_{\rm mod}} | \psi_0\ra e^{\frac{N}{2 g}  S[\psi_0]}
= \la \psi | e^{- \frac{N}{2 g} S}\e^{-t H_{\rm mod}} e^{\frac{N}{2 g}  S}| \psi_0\ra 
\eeq
where $H_{\rm mod}$ is the Hamiltonian corresponding to the path integral  \rf{d7}:
\beq\label{d10}
H_{\rm mod}(\psi,p) = 
 -\frac{g}{N} \sum_{i,j=1}^N \frac{\prt}{ \prt \psi_{ij}} \frac{\prt}{\prt \psi_{ji}}+ N V(\psi). 
\eeq
For a given action (of a single real variable) $S(x)/g$ and 
the associated Fokker-Planck Hamiltonian $\CH_{\rm fp}$, a similarity 
transformation leads to a modified Hamiltonian $\CH_{\rm mod}$ as follows
\beq\label{d11}
\CH_{\rm fp} = - \frac{\prt}{\prt x}\Big(g \frac{\prt}{\prt x}  +
 \frac{\prt S}{\prt x}\Big) \to 
\CH_{\rm mod} = \e^{S/2g} \CH_{\rm fp} \e^{-S/2g} = 
  -\frac{\prt}{\prt x}g \frac{\prt}{\prt x} +V(x)
\eeq
where 
\beq\label{d12}
V(x) =  \frac{1}{4g}\Big( \frac{\prt S}{\prt x}\Big)^2
- \frac{1}{2} \frac{\prt^2 S}{\prt x^2}, \quad {\rm and} \quad \CH_{\rm mod} = 
R^\dg(x) R(x), \quad R = \sqrt{g} \frac{\prt}{\prt x} + \frac{1}{2\sqrt{g}}\frac{\prt S}{\prt x}.
\eeq
Thus $\CH_{\rm mod}$ is Hermitian and positive semidefinite and defined on the real 
$x$-axis and $ \e^{-S(x)/2g}$ is an eigenfunction corresponding to the eigenvalue zero, 
but it is not necessarily normalizable. That depends on the action $S(x)$. 
Finally, from eq.~\rf{d11} we have 
\beq\label{d13}
\e^{-t\CH_{\rm fp}} = \e^{-S/2g} \e^{-t \CH_{\rm mod}} \e^{S/2g}.
\eeq 
All this applies to our more general situation where we have an action 
$N S(\psi)/g$: 
\beq\label{d14}
\e^{-tH_{\rm fp}} = \e^{-NS/2g} \e^{-t H_{\rm mod}} \e^{NS/2g}, \quad 
P(\psi,t) = \la \psi | e^{- \frac{N}{2 g} S}\e^{-t H_{\rm mod}} e^{\frac{N}{2 g}  S}| \psi_0\ra=
\la \psi| \e^{-t H_{\rm fp}} | \psi_0\ra
\eeq
as we wanted to show. We will return to $H_{\rm mod}$ in Sec. \ref{finite-n}.

\section*{Appendix 2}

We list here the various representations of $H_{\rm sft}$. The calculations 
going from variables $\Phi(\ell)$ to $\tPhi(z)$ and to $\Phi_n$ can be found
in \cite{aw}.

\bea 
\lefteqn{g H_{\rm fp}^\dg = H_{\rm sft} =  \sum_{i,j=1}^N\left[ 
 \Big(\frac{\partial }{ \partial \psi_{ji}  } \Tr \big(\lam \psi - \frac{1}{3} \psi^3\big)\Big)
 \frac{\partial}{\partial \psi_{ij}} -
 \frac{1}{N} \frac{\partial}{\partial \psi_{ji}} g \frac{\partial}{\partial \psi_{ij}} \right].}
 \label{j16} \\
\lefteqn{H_{\rm sft}  = 
\int^{\infty}_0 \frac{d\ell}{\ell}\, \Phi (\ell)  \left( -  \ell  \frac{\partial^2}{\partial \ell^2} + \lambda \ell \right) \ell \Pi (\ell) - \int_0^\infty d\ell\, \del(\ell)\, \Pi(\ell) } \label{j18a} \\
&& - g \int^{\infty}_0d\ell \int^{\infty}_0d\ell'\, \Phi (\ell) \Phi (\ell')(\ell +\ell') \Pi (\ell + \ell')
- \frac{g}{N^2} \int^{\infty}_0d\ell \int^{\infty}_0d\ell'\ \Phi (\ell + \ell')  \ell \Pi (\ell) \ell' \Pi (\ell').
\nonumber\\
 \lefteqn{H_{\rm sft}  = \int_{-i \infty}^{i \infty} \frac{dz}{2\pi i } 
 \tPhi (z) \left(z^2 \! -\! \lam \right)  \partial_z \tPi (-z)  -  
 \int_{-i \infty}^{i \infty} \frac{dz}{2\pi i } \tPi(-z)}\nonumber\\
 &&
 -g\int_{-i \infty}^{i \infty} \frac{dz}{2\pi i } \tPhi^2 (z) \partial_z \tPi (-z)-
  \frac{g}{N^2}  \int_{-i \infty}^{i \infty} \frac{dz}{2\pi i }\tPhi (z) (\partial_z \tPi (-z))^2.
 \label{j17}\\
\lefteqn{ H_{\text{sft}} 
=  - \sum^{\infty}_{n=1} \Phi_{n+1} n \Pi_n + \lam \sum^{\infty}_{n=1} \Phi_{n-1} n \Pi_n }
\nonumber \\
& & - g\sum^{\infty}_{n=2} \sum^{n-2}_{r=0} \Phi_{r} \Phi_{n-r-2}\ n \Pi_n 
- \frac{g}{N^2} \sum^{\infty}_{n=1} \sum^{\infty}_{m=1} \Phi_{m+n-2}\ n \Pi_n m \Pi_m .
\label{j11}
\eea

\end{document}